\documentclass[%
reprint,
twocolumn,
notitlepage,
superscriptaddress,
amsmath,amssymb,
floatfix,
pra,
]{revtex4-2}
\usepackage{graphicx}% Include figure files
\usepackage{siunitx}
\usepackage{subfigure}
\usepackage{dcolumn}% Align table columns on decimal point
\usepackage{bm}% bold math
\usepackage[mathlines]{lineno}% Enable numbering of text and display math
\graphicspath{{./}{figure/}}
\usepackage{array}
\usepackage{braket}
\usepackage{diagbox}
\usepackage{appendix}
\usepackage{multirow}
\usepackage{color,bbm}

\newcolumntype{.}{D{.}{.}{-1}}
\usepackage{amsopn}
\usepackage[colorlinks,linkcolor=blue, anchorcolor=blue, urlcolor=blue, citecolor=blue]{hyperref}
\usepackage{epstopdf}
\begin{document}

	\title {Security evaluation framework for integrated photonic components in quantum key distribution}% Force line breaks with \\
	\author{Chenyu Xu}
\affiliation {Guangxi Key Laboratory for Relativistic Astrophysics, School of Physical Science and Technology, Guangxi University, Nanning 530004, China}

\author{Zhenbin Zhang}
\thanks{Corresponding author: zhangzhenbin@gxu.edu.cn}
\affiliation {Guangxi Key Laboratory for Relativistic Astrophysics, School of Physical Science and Technology, Guangxi University, Nanning 530004, China}

\author{Ziji Wang}
\affiliation {Guangxi Key Laboratory for Relativistic Astrophysics, School of Physical Science and Technology, Guangxi University, Nanning 530004, China}

\author{Xinze Li}
\affiliation {Guangxi Key Laboratory for Relativistic Astrophysics, School of Physical Science and Technology, Guangxi University, Nanning 530004, China}

\author{Zijian Li}
\affiliation {Guangxi Key Laboratory for Relativistic Astrophysics, School of Physical Science and Technology, Guangxi University, Nanning 530004, China}

\author{Yongqiang Du}
\affiliation {Guangxi Key Laboratory for Relativistic Astrophysics, School of Physical Science and Technology, Guangxi University, Nanning 530004, China}

% \author{Zhenrong Zhang}
%\affiliation {Guangxi Key Laboratory of Multimedia Communications and Network Technology, School of Computer, Electronics, and Information, Guangxi University, Nanning 530004, China}

\author{Kejin Wei}
\thanks{Corresponding author: kjwei@gxu.edu.cn}
\affiliation {Guangxi Key Laboratory for Relativistic Astrophysics, School of Physical Science and Technology, Guangxi University, Nanning 530004, China}
	
\begin{abstract}

Integrated photonics provides a promising platform for compact, robust, and scalable quantum key distribution (QKD) systems. Current integrated QKD systems predominantly rely on standard process design kits developed for classical optical communications. Such components may satisfy conventional performance specifications while violating the device assumptions required in security proofs. This is because minor device imperfections---tolerated in classical optical communications---can introduce critical security risks in QKD systems. In this work, we introduce a framework that enables the evaluation of components in chip-based QKD. The framework combines device-level electromagnetic simulations with system-level compact modeling to characterize device non-idealities, evaluate their impact on QKD security, and assess countermeasures before chip fabrication. We demonstrate the framework through two case studies: a multimode interferometer used for passive basis selection at the receiver and a carrier-depletion phase modulator used for state preparation at the transmitter. These studies confirm that the framework provides actionable pathways to incorporate security considerations into the early stages of QKD chip design, offering practical support for the development of high-security integrated QKD systems.

\end{abstract}
\maketitle

\section{Introduction}

Quantum key distribution (QKD) provides a route to cryptographic key establishment whose security is grounded in quantum mechanics rather than computational assumptions~\cite{BB84}. Over the past few decades, QKD has evolved from proof-of-concept demonstrations~\cite{bennett1992experimental,gobby2004quantum,zhao2006experimental,schmitt2007experimental,rosenberg2007long,liu2013experimental,chen2020sending,ma2021simple,liu2023experimental,hu2023proof,hajomer2024long,tian2025reference} to practical implementations, including field-deployed quantum networks~\cite{chen2021implementation,brauer2024linking,zahidy2024quantum,zhu2024field,williams2024field,wu2025integration,guan2026field} and satellite-based links~\cite{chen2021integrated,khmelev2024eurasian,li2025microsatellite,dutta2025satellite}. With advances in the practical implementation of QKD, the central challenge has turned to the scalable manufacturing of cost-effective, high-performance systems.

Integrated photonics offers stability, a smaller footprint, scalable manufacturability, and the ability to integrate multiple optical functions on a single platform for building QKD systems. To enable large-scale practical deployment of QKD, current systems are transitioning from implementations based on discrete bulk optical components to highly integrated architectures~\cite{geng2019stable,ng2026gigabit,wei2020high,cao2020chip,li2023high,wei2023resource,kong2020photonic,du2025chip,du2025source,tagliavacche2025frequency,liao2025experimental,hajomer2026chip,sibson2017chip,beutel2023hybrid,nicolich2025integrated,zheng2026large,zhang2025high,aldama2025integrated,heo2025lnoi_qkd,wang2025lnoi_encoder,finco2024lnoi_entangled,lin2025integrated}. Integrated QKD systems are being demonstrated across multiple platforms, including silicon-on-insulator~\cite{geng2019stable,ng2026gigabit,wei2020high,cao2020chip,hajomer2026chip,li2023high,wei2023resource,kong2020photonic,du2025chip,du2025source,tagliavacche2025frequency,liao2025experimental}, indium phosphide~\cite{sibson2017chip,beutel2023hybrid,nicolich2025integrated,zheng2026large,zhang2025high,aldama2025integrated}, and thin-film lithium niobate platforms~\cite{heo2025lnoi_qkd,wang2025lnoi_encoder,finco2024lnoi_entangled,lin2025integrated}. These developments indicate that integrated photonics will play an increasingly important role in future quantum communication infrastructure.

However, this transition introduces new security challenges. In many chip-based demonstrations, the components are selected from process design kits (PDKs) originally developed for classical optical communication. These PDKs are optimized for metrics such as functionality, yield, insertion loss, bandwidth, and fabrication tolerance, but are typically not specified according to the rigorous assumptions required for QKD security. Consequently, the physical behavior of these components may deviate from security assumptions, creating vulnerabilities. In fact, abundant evidence shows that eavesdropper (Eve) can exploit device flaws often neglected in classical optical communications, such as state-preparation loss~\cite{li2018secure,ye2022transmittance}, backward reflections~\cite{tan2021chip,johlinger2024physical}, photorefractive variations~\cite{ye2023induced,han2023effect,teng2023arbitrary,lu2023hacking,kang2025effect}, driver power analysis~\cite{zheng2021quantum}, or free-carrier-induced instabilities~\cite{li2021practical,li2026security} to introduce severe security loopholes. These security risks are usually overlooked during the chip design stage and are often only discovered after fabrication, necessitating a redesign. Such iterative cycles delay the production of practically secure QKD chips. 

To address this issue, we present a simulation-based security evaluation framework for components in chip-based QKD. The framework operates in three stages, including component characterization and functional feasibility verification, security vulnerability assessment, and defense strategy design and validation. It connects device-level electromagnetic simulation, which characterizes component scattering parameters under varied inputs, to system-level compact modeling. This connection enables the quantification of how component non-idealities affect protocol-level metrics, including the quantum bit error rate and secure key rate. To demonstrate the applicability of the proposed framework across different classes of integrated photonic components, we examine two representative case studies: a passive multimode interferometer (MMI) for basis selection at the receiver, and an active carrier-depletion phase modulator for quantum state preparation at the transmitter.

 Through these case studies, the framework systematically verifies device functionality, identifies and quantifies security risks arising from component non-idealities (e.g., wavelength-dependent splitting in MMI and phase-dependent loss in modulators), and validates targeted countermeasures. Implementing this evaluation workflow prior to chip fabrication is conducive to identifying and mitigating potential security risks during the chip design flow, providing a practical analysis tool for developing high-security integrated QKD chips.

The remainder of this paper is organized as follows. Sec.~\ref{section2} introduces the proposed security evaluation framework for integrated photonic components in chip-based QKD systems. Sec.~\ref{section3} applies the framework to a passive MMI used in the receiver-side basis-selection module, covering component characterization and functional feasibility analysis, security assessment of wavelength-dependent splitting, evaluation of the resulting impact on the secret key rate, and the design and validation of a corresponding filtering-based mitigation strategy. Sec.~\ref{section4} applies the same framework to a carrier-depletion phase modulator in the transmitter-side state-encoding module, focusing on its phase-dependent loss, the resulting state-dependent non-idealities, and the evaluation of an attenuation-compensation strategy. Sec.~\ref{section5} concludes the paper, discusses the scope of the present study and future research directions.

\section{Evaluation Framework for Components in Chip-Based QKD} \label{section2}

The deployment of a secure and reliable QKD chip solution typically involves several sequential stages: design, tape-out, experimental characterization, and security analysis. Conventionally, the design process begins with the selection of a QKD protocol and the definition of architecture. Subsequently, suitable PDKs are selected based on the required functionalities of these modules. The components are then constructed according to the PDK specifications, followed by the assembly of these devices into a complete chip layout. After this stage, the design proceeds directly to tape-out and fabrication. The manufactured chips are then subjected to performance testing and security analysis.

Since PDKs are mature solutions from classical optical communications, QKD chips designed using these libraries often exhibit excellent performance during functional testing. Yet, this paradigm offers no security guarantees. Classical optical communications prioritize functional feasibility; consequently, PDKs developed for these applications are optimized solely for performance-related parameters. In stark contrast, QKD imposes far stricter security requirements on its components. Certain imperfections tolerated in classical systems may not degrade the functional performance of the device but can introduce severe security loopholes in QKD. Overlooking these aspects, standard PDKs cause conventional QKD chips to fail post-fabrication security evaluations and require complete redesign, wasting resources and delaying the deployment of truly secure QKD solutions.

\begin{figure*}[t]
	\centering
	\includegraphics[width=0.8\linewidth]{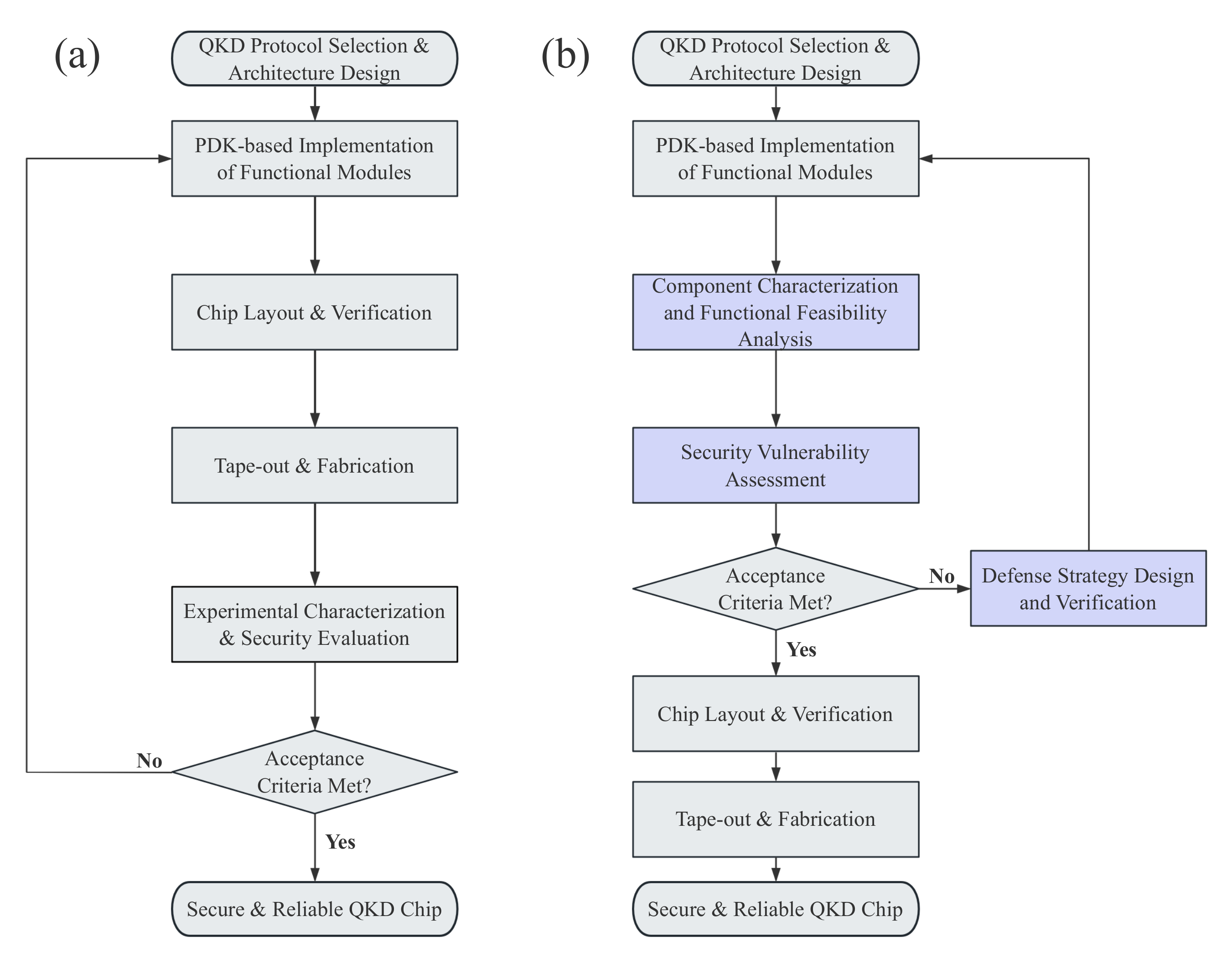}
	\caption{
		Comparison of the conventional and security-by-design workflows for QKD chips. (a) Conventional workflow: security evaluation is performed after fabrication, potentially requiring design iterations if the acceptance criteria are not met. (b) Security-by-design workflow: security assumptions guide component characterization and functional feasibility analysis, security vulnerability assessment, and defense strategy design and verification before fabrication, enabling potential security risks to be identified and addressed during the design stage. Gray boxes represent common design stages, while purple boxes highlight the additional security-related stages introduced in the proposed workflow.
	}
	\label{fig:framework}
\end{figure*}

To address this critical gap and break this costly cycle, we propose an evaluation framework for components in chip-based QKD that fundamentally shifts from reliance on off-the-shelf PDK data to physics-based device modeling. As illustrated in Fig.~\ref{fig:framework}, instead of directly using the device parameters provided by PDKs, our workflow constructs high-fidelity simulation models of components through electromagnetic simulations. By extracting bias-dependent scattering parameters (S-parameters) from these simulations and integrating them into system-level quantum protocol analysis, our approach identifies and mitigates physical-layer vulnerabilities prior to fabrication. This eliminates the need for post-fabrication redesign loops, prevents the wastage of tape-out resources, and significantly shortens the development cycle, accelerating the realization of secure and reliable QKD chip solutions.

\noindent (i) \textbf{Component Characterization and Functional Feasibility Analysis} 

 A QKD system consists of functional modules, each associated with specific security assumptions. When a component is used to implement a particular module, these assumptions impose constraints on its key physical parameters. Accordingly, component characterization begins by identifying these parameters based on the component function and the corresponding security assumptions. The evaluation then considers two aspects:

\begin{enumerate}
 \item[(1)] Functional feasibility and compliance with security constraints. The component must perform its intended function under prescribed operating conditions, and its key physical parameters must satisfy the corresponding security constraints.

\item[(2)] Response to adversarial manipulation. The assessment examines whether Eve can manipulate accessible physical degrees of freedom to alter the key physical parameters, potentially causing them to violate the corresponding security constraints.
\end{enumerate}

 In practice, device responses may be influenced by numerous physical factors, making it impractical to include all of them as independent simulation variables. Therefore, the relevant physical degrees of freedom are selected according to the component function, the key physical parameters, and the adopted operating conditions.

 Based on these criteria, the relevant parameter space for device-level simulation is defined.
 Device-level simulation software, such as Lumerical FDTD or MODE, can be used to build structural models of these devices. Numerical simulation methods based on Maxwell's equations, like the Eigenmode Expansion (EME) method and the Finite-Difference Time-Domain (FDTD) method, are then employed to simulate the electromagnetic response of the device, thereby accurately characterizing its operational performance.

Following device-level simulations, an effective approach to analyzing critical functional parameters is to extract the scattering parameter matrix $\mathbf{S}(\mathbf{p})$ under various operating conditions. Here, we define $\mathcal{P}$ as the set of physical degrees of freedom, where each element $\mathbf{p} \in \mathcal{P}$ corresponds to a physical parameter, such as wavelength, polarization, and optical intensity. This matrix serves to fully characterize the input-output behavior of the device under the operating conditions defined by $\mathcal{P}$.

For an $N$-port component, the relationship between the input modal-amplitude vector $\mathbf{a}(\mathbf{p})$ and the output vector $\mathbf{b}(\mathbf{p})$ is given by:
\begin{equation}
	\mathbf{b}(\mathbf{p}) = \mathbf{S}(\mathbf{p}) \, \mathbf{a}(\mathbf{p}).
\end{equation}

From the simulated input-output relationships represented by the scattering parameter matrix, physical characteristics crucial for evaluating QKD performance and security are extracted. Specifically, the power transmittance $T_{ij}$, phase response $\phi_{ij}$, and insertion loss $IL_{ij}$ are computed as
\begin{equation}\label{T}	
	T_{ij}(\mathbf{p})= \left|S_{ij}(\mathbf{p})\right|^2,	
\end{equation}

\begin{equation}\label{phi}
	\phi_{ij}(\mathbf{p})= \arg\!\big(S_{ij}(\mathbf{p})\big),
\end{equation}

\begin{equation}\label{IL}
	IL_{ij}(\mathbf{p})= -10\log_{10}\!\big(T_{ij}(\mathbf{p})\big).
\end{equation}

Here, the matrix element $S_{ij}(\mathbf{p})$ represents the S-parameters from input port $j$ to output port $i$ under the physical parameter $\mathbf{p}$. where $i$ denotes the output port index and $j$ denotes the input port index.

After verifying the functional feasibility of the components, it is also essential to ensure that a QKD system composed of such devices can operate correctly. By importing the S-parameters into system-level simulation software, a compact model of the device can be constructed. In this work, we use Lumerical INTERCONNECT to build the photonic circuit netlist. Connecting these custom compact models with the built-in compact models of optical components provided by the software allows the assembly of a simulation model for the QKD chip, which can then be used to verify whether the system functions properly. 

 After the functional feasibility of the component has been verified at both the device and system levels, the characterized responses are carried forward to the security vulnerability assessment stage, where their deviations from the assumptions of the adopted QKD security model are examined.

\noindent (ii) \textbf{Security Vulnerability Assessment} 

Even if a component passes functional feasibility verification, it does not necessarily mean that it can be directly used in constructing a QKD chip. This is because a practical QKD system does not always operate under ideal conditions. In the presence of an eavesdropper, she may attack the communicating parties in various ways, causing components to deviate from their ideal working state and potentially introducing security vulnerabilities.

 The simulated $\mathbf{S}(\mathbf{p})$ obtained in the preceding stage provides the device response over physical degrees of freedom that may be controlled or influenced by Eve. By analyzing the corresponding security-relevant quantities, we can determine whether the component exhibits deviations from the physical constraints associated with the adopted QKD security assumptions. Such deviations indicate potential device-level vulnerabilities that require further evaluation at the system level.

Once a specific operating condition that causes the component's physical properties to deviate from the ideal security assumption model is identified, the corresponding $\mathbf{S}(\mathbf{p})$ can be extracted and imported into system-level simulation software. This allows us to analyze how Eve could exploit such non-ideal behavior of the component to attack the QKD system, and to construct and simulate related attack scenarios.

At this stage, leveraging simulation data from the component characterization stage uncovers potential flaws in the component, while system-level simulation enables the analysis and verification of attack strategies that Eve could employ by exploiting these flaws. Subsequently, established practical QKD security analysis methods can be applied to evaluate the security risks introduced by the component's imperfections and to quantitatively assess their impact on key parameters of the QKD system.

\noindent (iii) \textbf{Defense Strategy Design and Verification}

Based on the analyses conducted in the previous stages, potential security vulnerabilities arising from imperfect components and the corresponding attack strategies that Eve might exploit are identified. Informed by these insights, targeted countermeasures can be designed, such as incorporating defensive components or modifying the system architecture to mitigate specific vulnerabilities. The feasibility and effectiveness of these countermeasures can then be evaluated through system-level simulation. By following this methodology, potential security risks can be thoroughly assessed and addressed during the chip design flow, rather than waiting for post-deployment remedial actions after the QKD system is operational.

\section{Application Example of MMI}
	\label{section3}
In this section, we demonstrate the applicability of the proposed framework through a representative case study focusing on the MMI, a fundamental component in photonic integrated circuits. First, we examine the feasibility of implementing an MMI for passive basis selection in a QKD receiver chip and characterize the variations in its key physical parameters across diverse configurations. Subsequently, we identified the security vulnerabilities arising from its non-ideal characteristics and simulated potential attacks. Accordingly, by mapping the device's key physical characteristics to security parameters, we quantitatively evaluated the impact of device imperfection on the secret key rate. Finally, we devised targeted countermeasures and verified their efficacy.

\subsection{MMI Characterization and Functional Feasibility Analysis}\label{section3A}

In the construction of the receiver chip for a QKD system, the $2\times2$ MMI is typically utilized as a beam splitter (BS) to enable passive basis selection. 
The security assumption governing the basis selection module requires that the module's basis selection must be strictly random, and that this randomness must not be susceptible to manipulation via any dimensions controllable by Eve.
 To meet the randomness requirement for basis selection in the QKD protocol, a photon must have an equal probability of being directed to each of the two output ports of the BS. This condition requires that the key physical parameter relevant to this security assumption, which is the splitting ratio, must remain strictly at 1:1 under all possible operating conditions.

If the receiver operates in a stable operating environment, evaluating the reliability of MMI deployed in the basis selection module requires two critical considerations. First, identifying the geometric configurations of MMI that maintain a strict 1:1 splitting ratio for incident signal light under prescribed operating conditions. Second, characterizing variations in the splitting ratio under physical degrees of freedom controllable by Eve. For MMI, Eve may perturb the splitting ratio by manipulating the wavelength, polarization, or intensity of light propagating through the device. Guided by these two considerations, we conduct device simulations and extract the relevant scattering parameters.

\begin{figure}[t]
	\centering
	\includegraphics[width=1\linewidth]{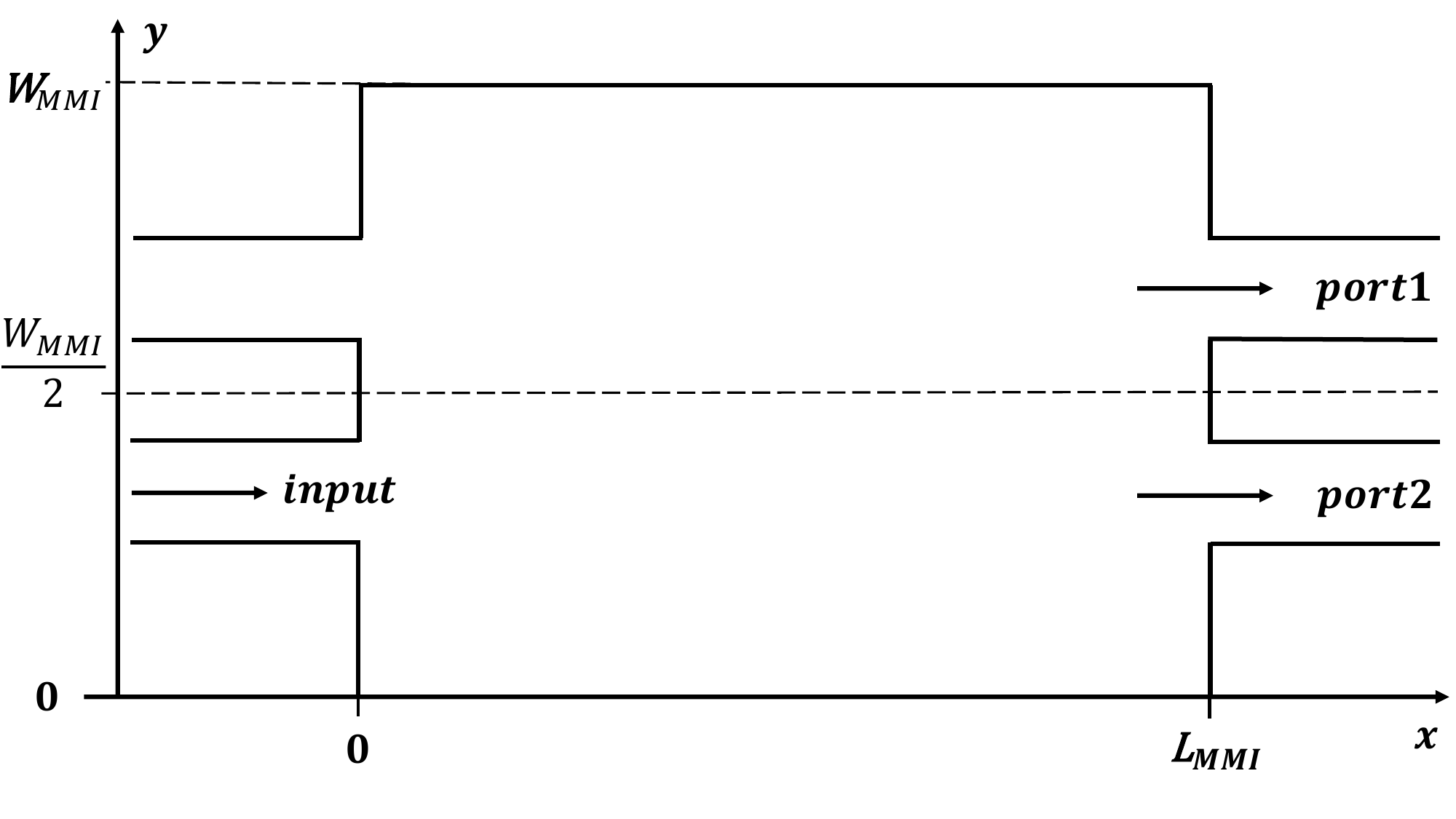}
	\caption{2-D schematic diagram of a $2\times2$ MMI. The longitudinal direction (x-axis) and the transverse coordinate across the MMI width (y-axis) are represented by the horizontal and vertical axes, respectively. Light enters through the input port and exits via the two output ports (port~1 and port~2).
	}
	\label{MMI-structure}
\end{figure}

A $2\times2$ MMI structure is shown in Fig.~\ref{MMI-structure}. It consists of two input ports, two output ports, and a multimode interference region formed by a multimode waveguide of width $W_{\rm MMI}$ and length $L_{\rm MMI}$. The input and output ports are positioned at the transverse coordinates $x = W_{\rm MMI}/2 \pm W_{\rm MMI}/6$ at the respective interfaces of the multimode interference region. Based on the self-imaging principle~\cite{soldano2002optical}, the MMI can redistribute the spatial energy distribution of the optical field entering the multimode region, thereby enabling control of the splitting ratio between its two output ports, which are defined as port1 and port2. A $1:1$ splitting ratio is achieved by adjusting the length of the multimode interference region.

A simulation model of a $2\times2$ MMI with $1:1$ splitting ratio was constructed using the device-level electromagnetic simulation software Lumerical MODE. The MMI was designed on a standard silicon-on-insulator platform with a width $W_{\rm MMI}$ of \SI{6}{\micro\meter} and a thickness of 220~nm, while the widths of the input and output ports were set to \SI{1}{\micro\meter}. The multimode-region length $L_{\rm MMI}$ was numerically optimized to achieve a $1:1$ splitting ratio for the fundamental transverse electric (TE) mode at the operating wavelength of 1550~nm, yielding $L_{\rm MMI}=\SI{44.05}{\micro\meter}$. At this operating point, the simulated total insertion loss is 0.48~dB. Next, using the EME solver, we simulated the behavior of the fundamental transverse electric (TE) and transverse magnetic (TM) modes, which are the two orthogonal polarization states, as they pass through the MMI across the 1200--1800 nm wavelength range and extracted the S-parameters from both output ports. The wavelength step was set to 1 nm. According to Eq.~(\ref{T}), the transmission $T_1$ and $T_2$ of port~1 and port~2, at each wavelength can be calculated from the corresponding S-parameters. Thus, we can obtain the splitting ratio of the MMI. The splitting ratio for port~1 is defined as

\begin{equation}
	r = \frac{T_1}{T_1+T_2},
	\label{splitting_ratio}
\end{equation}

and $1-r$ for port~2.

\begin{figure}[t]
	\centering
	\includegraphics[width=1\linewidth]{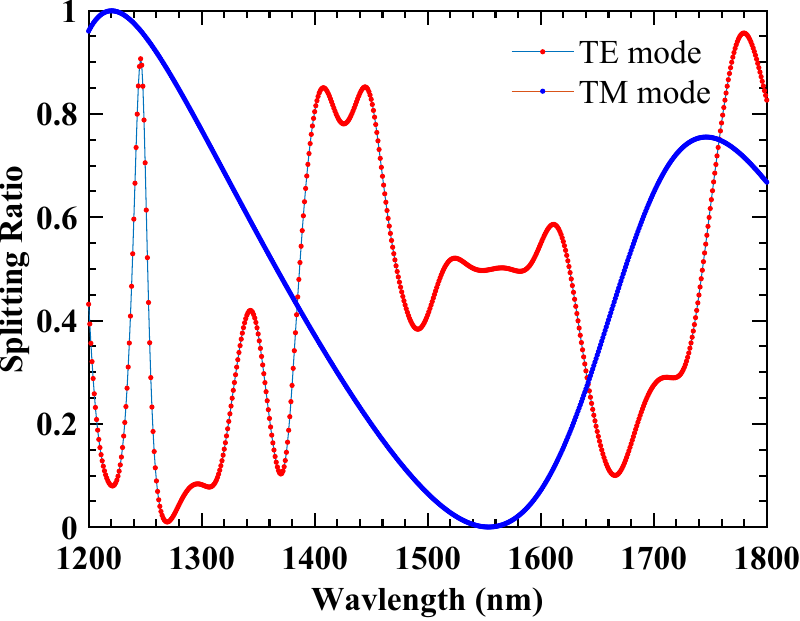}
	\caption{Splitting ratio at port~1 of the MMI for different polarizations over the 1200--1800 nm wavelength range. The blue line represents the splitting ratio for TE polarization, while the red line corresponds to TM polarization.}	
	\label{power_imbalance}
\end{figure}

Fig.~\ref{power_imbalance} shows the simulation results of the splitting ratio $r$, as a function of wavelength under different polarization modes. When TE-polarized light passes through the MMI, the splitting ratio remains near the ideal value of $0.5$ within the wavelength range of approximately $1540$--$1580~\mathrm{nm}$, indicating nearly equal power splitting between the two output ports around the designed wavelength band. Beyond this wavelength range, $r$ deviates significantly from $0.5$, revealing severe imbalance in the splitting characteristics; for example, at $1780~\mathrm{nm}$, $r= 0.96$, and at $1269~\mathrm{nm}$, $r= 0.01$. When TM-polarized light passes through the MMI, the splitting ratio approaches $0.5$ only at wavelengths of $1366~\mathrm{nm}$ and $1674~\mathrm{nm}$. 

Since quantum communication typically operates around the $1550~\mathrm{nm}$ band, and in the design of QKD receiver chips, light of different polarizations coupled from the channel into the chip is first converted to TE polarization via a polarization rotator splitter before passing through subsequent components, the simulation results confirm the functional feasibility of this component.

\begin{figure}[t]
	\centering
	\includegraphics[width=1\linewidth]{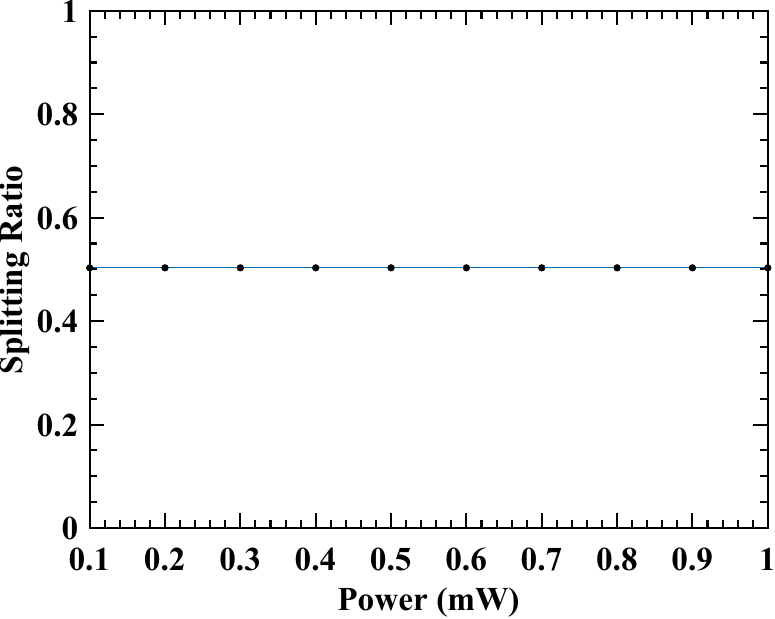}
	\caption{Splitting ratio at port~1 of the MMI as a function of input optical power. The input power is swept from 0.1 mW to 1 mW in steps of 0.1 mW.
	}\label{source}
\end{figure}

The robustness of the MMI was characterized by sweeping the input power from 0.1 to 1~mW at 1550 nm, a range covering the typical operating conditions of the QKD chips. As shown in Fig.~\ref{source}, $r$ remained constant at $0.503$, indicating negligible dependence on input power.

\begin{figure*}[t]
	\centering
	\includegraphics[width=0.9\linewidth]{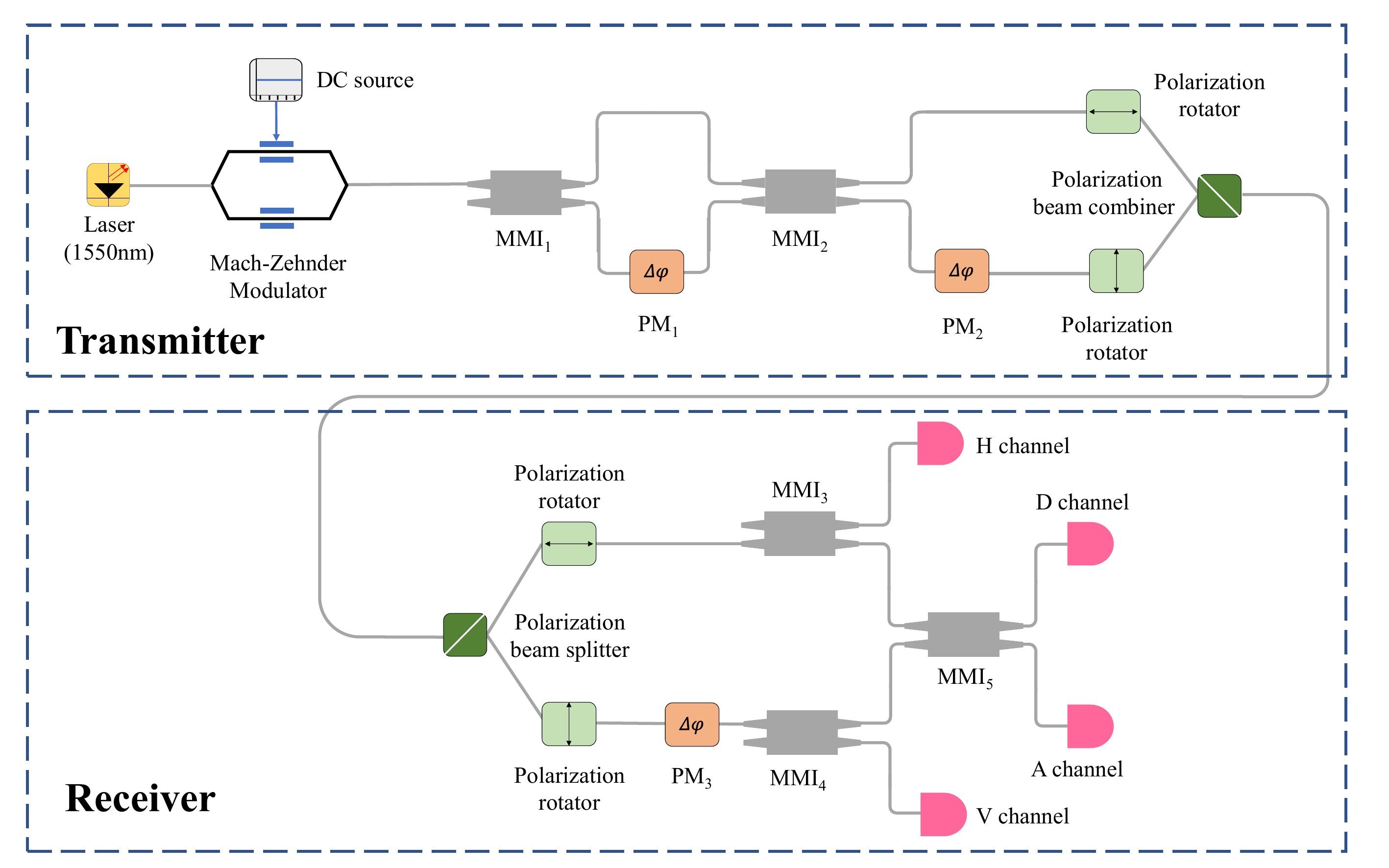}
	\caption{System-level simulation schematic constructed in Lumerical INTERCONNECT. The model combines the software's built-in compact device models (a continuous-wave laser with a wavelength of 1550~nm, polarization beam splitter, polarization beam combiner, polarization rotators, power meters, and phase modulators) with a custom-imported MMI model obtained from device-level simulations. The measured optical power is used to simulate the detector responses of each channel.}\label{cml}
\end{figure*}

Based on the simulation results, the S-parameters of the MMI were extracted and imported into the system-level simulation software Lumerical INTERCONNECT to build a compact model of the device. This model was then combined with the software's built-in optical component models, including a polarization beam splitter, two polarization rotators, and a phase modulator (PM), to construct a widely adopted passive polarization-decoding receiver chip circuit designed for measurements in two conjugate bases (e.g., rectilinear $|H\rangle$/$|V\rangle$ and diagonal $|D\rangle$/$|A\rangle$), which follows the configuration described in Ref.~\cite{kong2020photonic}. Subsequently, by constructing a complete simulation model of a QKD system based on the BB84 polarization encoding protocol, we evaluated the performance of the receiver chip circuit integrated with the MMI. The simulation model of the system is illustrated in Fig.~\ref{cml}.

In the receiver chip circuit, the incoming quantum signal is first separated into orthogonal polarization components by a polarization beam splitter. Given that the silicon photonic circuit operates in the TE mode, both components are rotated to the TE state using polarization rotators. Subsequently, the signals are processed by three $2 \times 2$ MMI (MMI\textsubscript{3}, MMI\textsubscript{4}, and MMI\textsubscript{5}). The photon first passes through MMI\textsubscript{3} or MMI\textsubscript{4}, which are used for passive basis selection. When the signal exits from port~1 of MMI\textsubscript{3} or MMI\textsubscript{4}, it is directed to an optical path implementing a \(Z\)-basis measurement. Conversely, when it exits from port~2, it is routed to MMI\textsubscript{5} to perform the diagonal (\(X\)) basis measurement. For signals with a wavelength of $1550~\mathrm{nm}$, the probabilities of being measured in the \(Z\) basis and the \(X\) basis are equal. PM\textsubscript{3} in the lower branch provides phase compensation to distinguish the two polarization components in the \(X\) basis.

To construct the complete QKD system model, the receiver model was connected to a transmitter model. The transmitter consists of an intensity encoding module and a polarization encoding module. A Mach-Zehnder modulator was employed to implement the intensity encoding module, with its attenuation controlled by a direct current (DC) voltage source. The polarization encoding module was built using two MMI, two phase modulators, two polarization rotators, and a polarization beam combiner. Light entering this module first passes through a path selector composed of MMI\textsubscript{1}, MMI\textsubscript{2}, and PM\textsubscript{1}. By tuning the phase shift imparted by PM\textsubscript{1} to $0$, $\pi$, or $\pi/2$, the output from MMI\textsubscript{2} can be directed exclusively to the lower branch, exclusively to the upper branch, or split equally between the two branches, respectively. Subsequently, the light propagates through a path-to-polarization converter consisting of PM\textsubscript{2}, two polarization rotators, and a polarization beam combiner. In the upper branch, a polarization rotator transforms the light into the TE polarization, corresponding to the $|H\rangle$ state. In the lower branch, another polarization rotator transforms the light into the TM polarization, corresponding to the $|V\rangle$ state. The two branches are then combined at the polarization beam combiner for output. PM\textsubscript{2} in the lower branch applies a 0 or $\pi$ phase shift to the $|V\rangle$ state. This configuration enables the generation of the four BB84 signal states: $|H\rangle$, $|V\rangle$, $|D\rangle$, and $|A\rangle$.

A continuous-wave laser served as the light source for the transmitter chip. At the output ports of the receiver chip, four power meters were connected to monitor the output power of each channel, thereby emulating the detection counts of single-photon detectors.

\begin{figure}[t]
	\centering
	\includegraphics[width=1\linewidth]{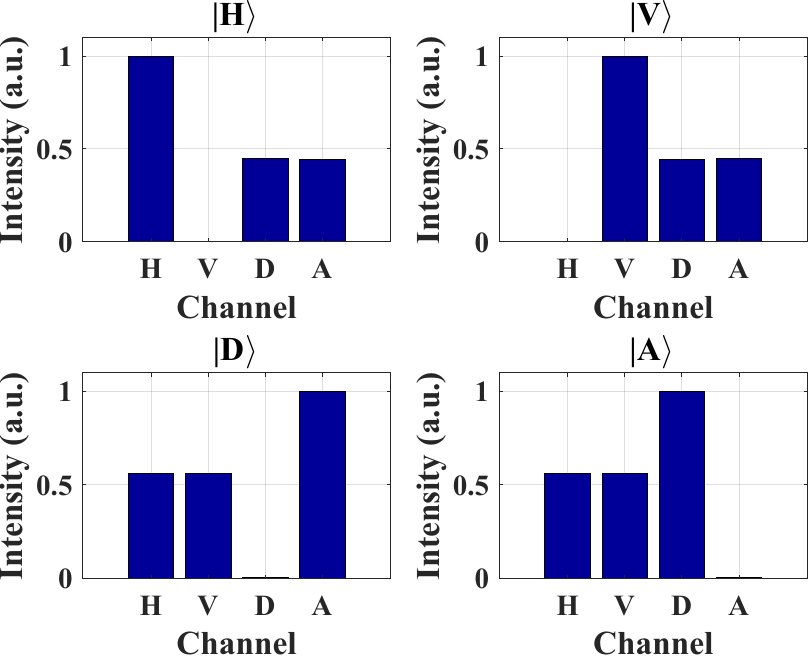}
	\caption{The detection results of different polarization states passing through the receiver under the non-attack condition. Alice uses a $1550~\mathrm{nm}$ laser to send four polarization-encoded quantum states to Bob: $|H\rangle$, $|V\rangle$, $|D\rangle$, and $|A\rangle$. If Bob chooses the matching basis, he obtains the correct detection result; if he chooses a mismatched basis, he will obtain a detection result with $50\%$ error rate.
	}\label{histogram_of_1550}
\end{figure}

The test results are shown in Fig.~\ref{histogram_of_1550}. It can be observed that the probability of a signal being directed to either of the two measurement bases is close to $1:1$. When the signal enters the correct basis, a response occurs only in the correct channel, while the channel corresponding to the orthogonal polarization shows no response. When the signal enters the incorrect basis, it randomly triggers a response in one of the two channels associated with that basis, with equal probability for both channels. The slight reduction in detection counts for the \(X\)-basis arises because signals routed to this basis traverse an additional MMI (MMI\textsubscript{5}), incurring marginally higher insertion loss than those routed to the \(Z\)-basis. This demonstrates that the receiver chip circuit constructed with the MMI functions correctly.

\subsection{Security Vulnerability Assessment Induced by MMI Imperfections}\label{section3B}

As shown in Fig.~\ref{power_imbalance}, the $2\times2$ MMI used in the passive basis selection module exhibited substantial wavelength dependence. This deviation from the idealized wavelength-independent BS model implies that the effective path assignment in the receiver can be strongly influenced by the optical wavelength. Such non-idealities must be explicitly incorporated into system modeling and security assessment.

Consequently, Eve can exploit this vulnerability to perform a wavelength-dependent intercept-and-resend attack~\cite{li2011attacking}. In this strategy, Eve first intercepts Alice's signal and measures it using a receiver identical to Bob's. Since the measurement basis is determined by the output port through which the signal exits the MMI, Eve can tailor the wavelength of her resent signal to force it toward a specific port. For instance, if Eve's measurement yields a $Z$-basis result, she prepares a new signal at a wavelength known to bias the MMI toward the $Z$-basis output port (port~1) before transmitting it to Bob. This forces Bob's measurement outcome to align with her own.

Specifically, the simulation results in Fig.~\ref{power_imbalance} indicate that Eve can send a signal at $1780\,\mathrm{nm}$ with $|H\rangle$ or $|V\rangle$ polarization to deterministically trigger a detection event in Bob's $H/V$ ($Z$-basis) channel. Conversely, sending a signal at $1269\,\mathrm{nm}$ with the same polarizations forces a detection event in Bob's $D/A$ ($X$-basis) channel.

\begin{figure*}[t]
	\centering
	\includegraphics[width=1\linewidth]{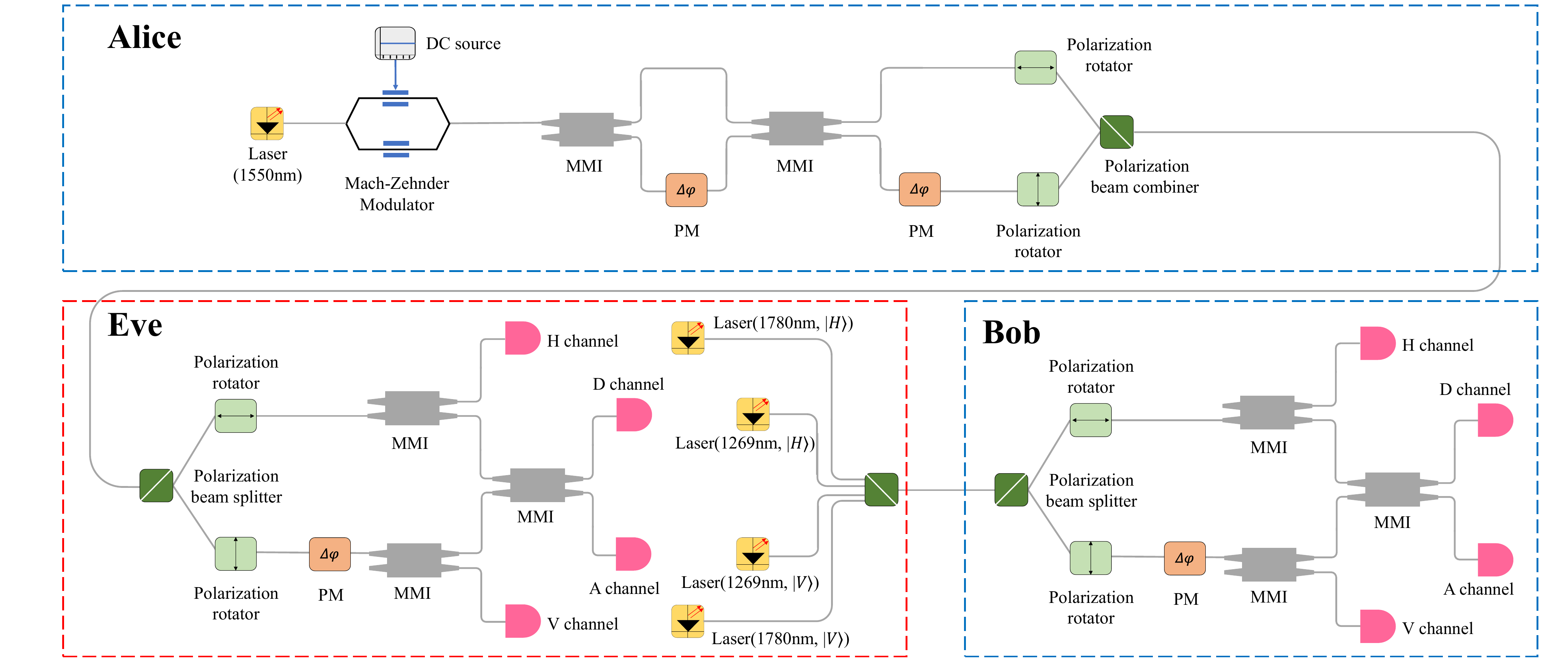}
	\caption{Attack simulation model implemented in Lumerical INTERCONNECT. In this scenario, Eve first intercepts Alice's signal and measures it using a receiver setup identical to Bob's. Based on the measurement outcome, she re-prepares and sends a forged signal to Bob to control Bob's detection response. Upon detecting the $|H\rangle$, $|V\rangle$, $|D\rangle$, or $|A\rangle$ state, Eve prepares forged quantum states with specific wavelengths and polarizations: $|H\rangle$ at 1780~nm, $|V\rangle$ at 1780~nm, $|H\rangle$ at 1269~nm, and $|V\rangle$ at 1269~nm, respectively.}\label{attack}
\end{figure*}

To validate this threat, we simulated Eve's attack using the test platform shown in Fig.~\ref{attack}. Eve injected adversarial signals at $1780~\mathrm{nm}$ and $1269~\mathrm{nm}$ to exploit the extreme asymmetry in the MMI's splitting ratio at these wavelengths. This allowed her to selectively route optical power to either the $Z$-basis or $X$-basis detectors, thereby deterministically controlling Bob's basis selection. In practice, wavelength-dependent receiver transmission losses and detector efficiencies lead to different detection count rates for signals of equal power at different wavelengths. Eve must therefore carefully adjust the power of the forged signals at each wavelength to reproduce the count rates expected during normal operation and avoid revealing the attack through count-rate anomalies.

\begin{figure}[t]
	\centering
	\includegraphics[width=1\linewidth]{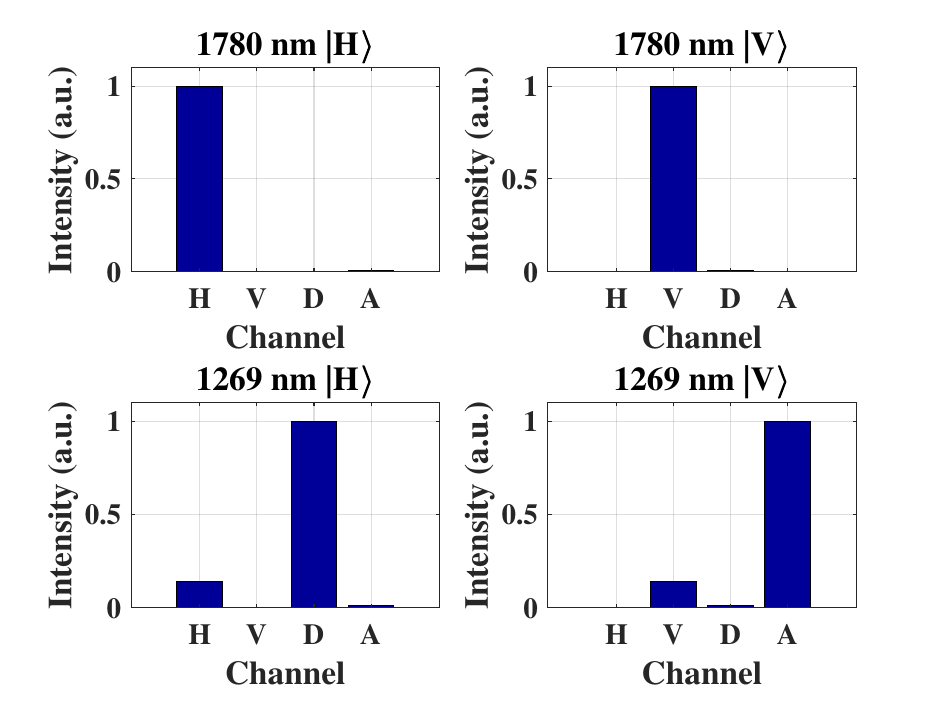}
	\caption{Detection results under Eve's wavelength-dependent attack. Signals at $1780~\mathrm{nm}$ ($|H\rangle/|V\rangle$) force detections in the $Z$-basis channels, while signals at $1269~\mathrm{nm}$ force detections in the $X$-basis channels.}
	\label{histogram_of_1780_1269}
\end{figure}

The simulation results are presented in Fig.~\ref{histogram_of_1780_1269}. At $1780~\mathrm{nm}$, the majority of the optical power was routed to the $Z$-basis port, resulting in a basis-selection probability ratio of approximately $148{:}1$ in favor of the $Z$ basis. At $1269~\mathrm{nm}$, the power was predominantly directed to the $X$-basis port, yielding a ratio of approximately $7.2{:}1$. These results confirm that the wavelength dependence of the integrated MMI enables Eve to effectively control Bob's basis choice by tuning the wavelength of her injected signals.

By analyzing the quantum bit error rate (QBER) induced by Eve's intercept-and-resend attack, we can quantify the extent to which Eve controls Bob's basis choice. As characterized in Section~\ref{section3A}, the $2\times2$ MMI passively routes photons to port~1 and port~2. Let $r_1$ and $r_2$ denote the probabilities that photons at $1780~\mathrm{nm}$ and $1269~\mathrm{nm}$ are routed to port~1, respectively, consistent with the splitting ratio defined in Eq.~(\ref{splitting_ratio}). The probabilities of being routed to port~2 are therefore $1-r_1$ and $1-r_2$. Based on the quantum state evolution and the associated measurement probabilities, we can calculate the error rates introduced in the $Z$ and $X$ bases during the attack, denoted as $E_Z$ and $E_X$, respectively~\cite{li2011attacking}:

\begin{equation}
	E_{Z}=\frac{1}{2}\left(\frac{r_{2}}{r_{1}+r_{2}}\right),
	\label{E_z}
\end{equation}

\begin{equation}
	E_{X}=\frac{\left(1-r_{2}\right) r_{2}+\frac{1}{2}\left[\left(1-r_{1}\right) r_{1}+\left(1-r_{1}\right)^{2}\right]}{\left(1-r_{2}\right)^{2}+\left(1-r_{2}\right) r_{2}+\left[\left(1-r_{1}\right) r_{1}+\left(1-r_{1}\right)^{2}\right]}.
	\label{E_x}
\end{equation}

In a protocol with balanced basis choice, the overall error rate $E$ introduced by the attack is given by:
\begin{equation}
	E=\frac{E_{Z}+E_{X}}{2}.
	\label{E}
\end{equation}

Based on Fig.~\ref{power_imbalance}, the values of $r_1$ and $r_2$ yield an error rate of $E_Z = 0.5\%$ for the $Z$ basis and $E_X = 2.9\%$ for the $X$ basis due to the attack. In the case of balanced basis choice protocol, the overall error rate caused by the attack is $1.7\%$, which is below the threshold error rate of $11\%$ and therefore is unlikely to be noticed by the legitimate parties.

According to previous studies on wavelength-dependent attacks of beam splitters~\cite{li2022security}, it is recommended to introduce a security alarm threshold corresponding to QBER. Once the error rate exceeds this threshold, an alarm is triggered and the communication is terminated, serving as an effective defense measure. Setting such a security threshold limits the information leaked to Eve when she cannot fully control Bob's basis choice. However, Eve can still reduce the induced error rate by intercepting only a fraction of Alice's signals. 

In this case, if the QBER threshold is set to $e_\mathrm{monitor}$, the probability $p_\mathrm{attack}$ with which Eve intercepts the signals must satisfy the following relation~\cite{li2022security}:

\begin{equation}
	p_{\text {attack}}\cdot E<e_{\text {monitor}}.
	\label{p_attack}
\end{equation}

By discarding the affected portion of the key, the resulting secure key rate $R$ can be expressed as~\cite{li2022security}:

\begin{equation}
	R \geq \frac{1}{2} p_{\mu}f\left[\left(1-p_{\text {attack }}\right) Q_{1}\left(1-H_{2}\left(e_{1}\right)\right)-leak _{EC}\right].
	\label{R}
\end{equation}

Here, $p_\mu$ is the probability of sending a signal state, $f$ is the repetition frequency, $Q_1$ is the single-photon gain, $e_1$ is the single-photon error rate, $leak_{EC}$ is the information leaked in the error correction stage, and $H_{2}(x)=-x \log_{2}x-(1-x) \log _{2}(1-x)$ denotes the binary Shannon entropy.

We numerically evaluate the QKD system under the proposed defense strategy, taking into account the partial attack constrained by the QBER monitoring threshold of 1\%. For simplicity, we assumed an infinitely long key to estimate the secure key rate, and neglected the detector dead-time effects and afterpulsing. In our simulation, the standard three-intensity decoy-state BB84 protocol (signal, weak decoy, and vacuum states) is adopted~\cite{kong2020photonic}. The average photon numbers of the signal, decoy states and vacuum states were set to 0.6, 0.15 and 0, respectively, with corresponding probabilities of 50\%, 25\% and 25\%. The repetition frequency at the transmitter was set to 10 MHz. The fiber link loss was set to 0.2~dB/km, detector efficiency to 80\%, dark count probability to $1.2\times10^{-6}$ per pulse, intrinsic error rate to 1\%, error correction efficiency to 1.16. 

\begin{figure}[t]
	\centering
	\includegraphics[width=1\linewidth]{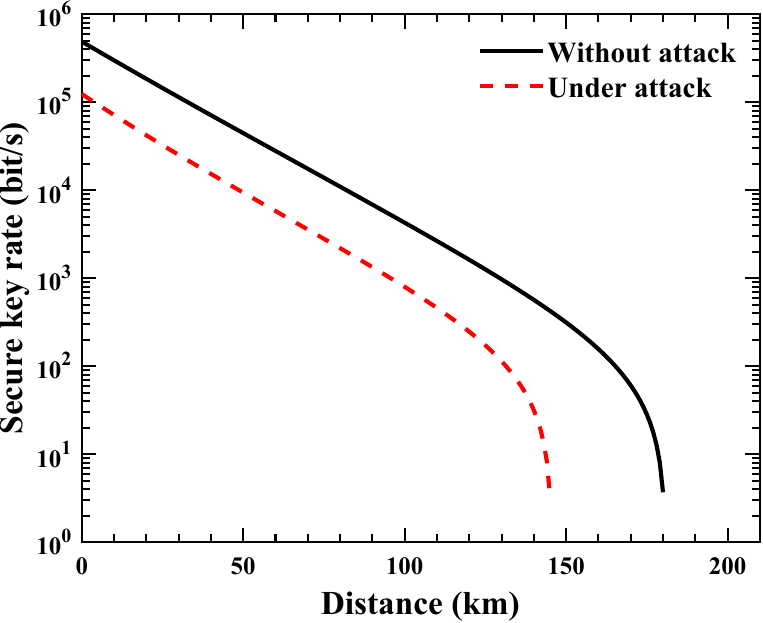}
	\caption{Simulated secure key rate under attack and normal operation. The solid black line indicates the baseline without attack. The red dashed line represents the key rate under attack, where Eve induces a QBER of $1\%$.}
	\label{SKR_vs_distance}
\end{figure}

The simulated secure key rate is presented in Fig.~\ref{SKR_vs_distance}. Compared with normal operation, the attack induces a severe degradation in the key rate and reduces the maximum transmission distance by approximately 35~km.

\subsection{Implementation and Validation of the Defense Strategy}\label{section3c}	

To successfully perform a wavelength-dependent attack against the MMI, Eve must send a forged signal to Bob with a wavelength far from the normal operating wavelength of the QKD system, whose splitting ratio through the MMI deviates significantly from 0.5. 

An effective countermeasure is to add a broadband bandpass filter at the receiver's input to restrict the transmission of light outside the operating band. In this way, if Eve sends a forged signal to Bob, the resulting detector counts will be significantly lower than those from Alice's legitimate signals.

\begin{figure}[t]
	\centering
	\includegraphics[width=1\linewidth]{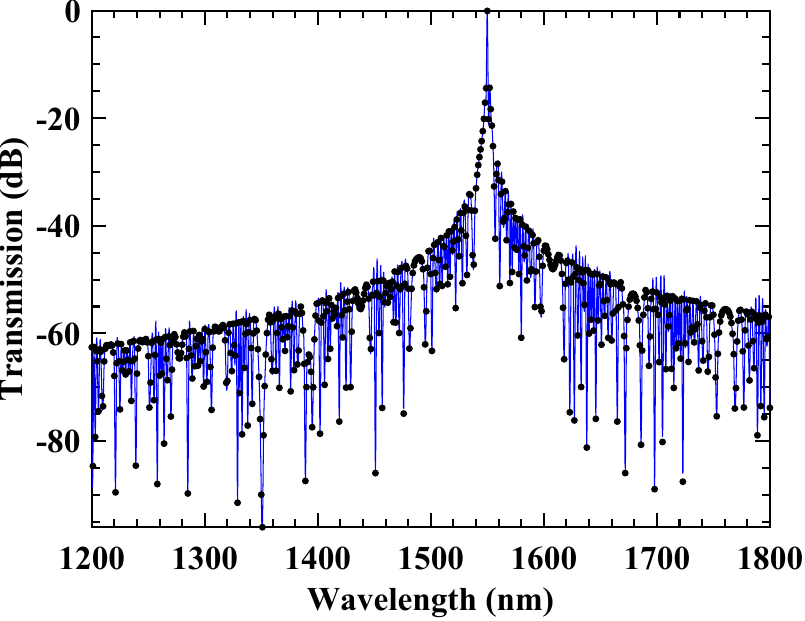}
	\caption{Reflection spectrum of the FBG across the 1200--1800 nm wavelength range. The solid blue line represents the interpolated data using a spline method to illustrate the filtering trend, with the original simulation points shown as black dots.
	}\label{fbg}
\end{figure}

In this work, we validated a defense strategy against Eve's attack employing a broadband bandpass filter constructed using a FBG and a circulator. The FBG reflects only light satisfying the Bragg condition, while the circulator extracts the reflected light. We constructed the FBG simulation model using the EME solver in Lumerical MODE. In this model, the fiber cladding radius was set to \SI{75}{\micro\meter} with a refractive index of $1.48$. The grating was inscribed in the core, which had a radius of \SI{25}{\micro\meter}. The refractive indices of the high-index and low-index regions were $1.5$ and $1.499$, respectively. The grating period was $517~\mathrm{nm}$ with a $50\%$ duty cycle, comprising a total of $20000$ periods. We scanned its reflectance across the $1200$--$1800~\mathrm{nm}$ wavelength range with a $1~\mathrm{nm}$ step size. As shown in Fig.~\ref{fbg}, the filter exhibits a sharp reflection peak only at $1550~\mathrm{nm}$, with a peak reflectance of $-0.07~\mathrm{dB}$. Light at out-of-band wavelengths is significantly suppressed, demonstrating excellent wide-spectrum filtering characteristics.

Based on the simulation results, the S-parameters were extracted and imported into Lumerical INTERCONNECT to construct a compact model of the FBG. This model was connected to the built-in circulator component to form a broadband bandpass filter. Subsequently, three stages of this filter were cascaded and integrated into the system model illustrated in Fig.~\ref{attack}, where it was placed at the input of the Bob's receiver chip circuit to evaluate the effectiveness of this countermeasure. 

\begin{figure}[t]
	\centering
	\includegraphics[width=1\linewidth]{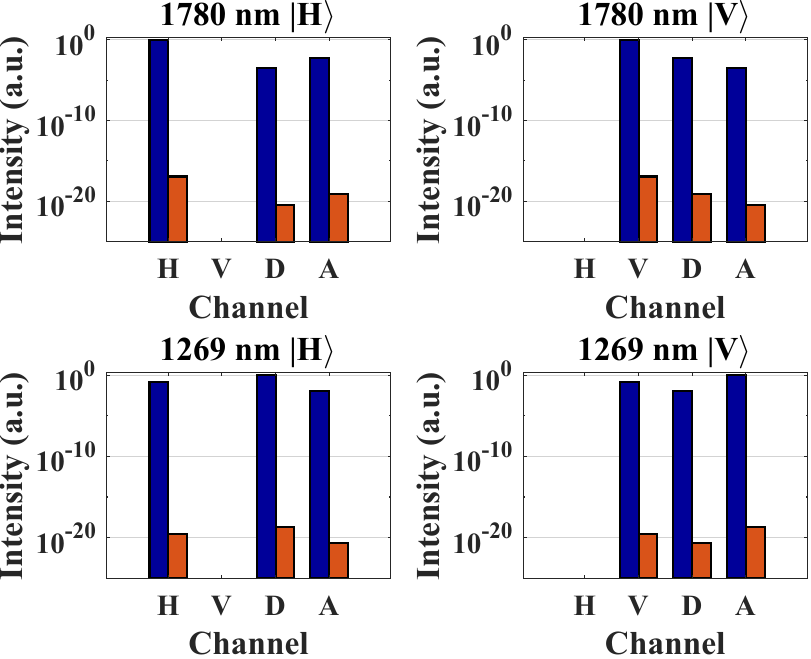}
	\caption{The detection results for each channel with and without filters are shown. The blue bars represent the results without filters, and the orange bars correspond to the detection results for each channel with the filters added.}
	\label{filter defense}
\end{figure}

We simulated and compared the channel responses of the receiver chip circuit to light with $|H\rangle$/$|V\rangle$ polarization at wavelength of 1780~nm and 1269~nm, which as described in Sec. \ref{section3B}, can be exploited by Eve to manipulate Bob's detection outcomes. The responses were evaluated both with and without the filter added. The results are shown in Fig.~\ref{filter defense}, where the blue bars represent the channel responses without filters, and the orange bars represent the responses with filters. 

The filters introduce 169.27~dB and 186.54~dB attenuation at 1780~nm and 1269~nm, respectively, while imposing only 0.21~dB loss on legitimate 1550~nm signals. Since the chip-fiber interface suffers permanent damage at incident powers above 1.6~W~\cite{ruzhitskaya2020laser}, we take 1.6~W (32.04~dBm) as the maximum tolerable injection power. At this limit, the remaining powers after the cascaded filters are $-137.23~\mathrm{dBm}$ at $1780~\mathrm{nm}$ and $-154.50~\mathrm{dBm}$ at $1269~\mathrm{nm}$. For comparison, legitimate $1550~\mathrm{nm}$ quantum signals with an average photon number of 0.6 and a repetition rate of $10~\mathrm{MHz}$ yield a received power of $-125.45~\mathrm{dBm}$ at the maximum simulated transmission distance, exceeding the remaining powers of both attack signals. Thus, even at the maximum tolerable injection power, Eve cannot compensate for the attenuation of the cascaded filters sufficiently to bring the attack signals to a power level comparable to that of the legitimate received signal. Consequently, the probability of a successful manipulation is reduced to a level where the attack no longer threatens the security of the QKD system.	

\section[Application Example of Phase Modulator]{Application Example of Phase Modulator}
\label{section4}

{In the previous section, we applied the proposed framework to a receiver-side MMI, characterizing its wavelength-dependent splitting behavior, evaluating its security implications, and assessing a filtering countermeasure. Here, we apply the same framework to a transmitter-side carrier-depletion phase modulator under nominal operating conditions, characterizing its intrinsic phase-dependent loss, examining the resulting state-dependent non-idealities, and evaluating an attenuation-compensation strategy.}

\subsection[Phase Modulator Characterization and Functional Feasibility Analysis]{Phase Modulator Characterization and Functional Feasibility Analysis}
\label{section4A}

 In section~\ref{section3A}, we employed idealized component models to construct the encoding module of the transmitter chip, including idealized phase modulators, to isolate variables and enable unambiguous standalone characterization of the MMI's intrinsic non-ideal characteristics. This implies perfect compliance with the requisite security assumptions, one of which mandates that the encoding module impart modulation exclusively along the desired encoding dimension, without incurring side-channel leakage correlated with the encoding dimension along any other degree of freedom. In practice, however, practical phase modulators fail to satisfy this assumption perfectly. Notably, phase-dependent loss in individual phase modulators and the resultant polarization-dependent loss in composite polarization modulation modules have been reported in the literature. In this section, we construct a simulation model of a widely adopted carrier-depletion phase modulator to verify its functional feasibility. Furthermore, we quantitatively characterize its intrinsic phase-dependent loss and the polarization-dependent loss of the polarization modulator constructed from it, thereby reproducing and analyzing these non-ideal behaviors in a system-level context.

\begin{figure}[t]
 \centering
 \includegraphics[width=1\linewidth]{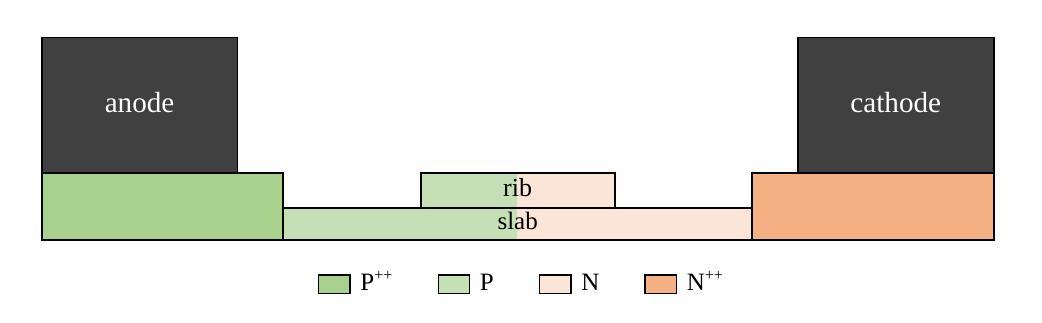} 
 \caption{ Two-dimensional cross-sectional schematic of the carrier-depletion phase modulator, showing the silicon rib, slab, and aluminum anode and cathode contacts. The colors indicate the P$^{++}$, P, N, and N$^{++}$ doped regions, as defined in the legend. }
 \label{fig:cross_section}
\end{figure}

 The carrier-depletion phase modulator simulation model is implemented as a two-dimensional cross-sectional structure constructed via Lumerical CHARGE on a standard silicon-on-insulator (SOI) platform with a buried oxide (BOX) layer, as illustrated in Fig.~\ref{fig:cross_section}. 

 The device uses a silicon rib waveguide. The central rib is 0.5~\textmu m wide and extends 0.13~\textmu m above a silicon slab. The slab is 5~\textmu m wide and 0.09~\textmu m thick. A raised silicon region is located on each side of the rib. Each region is 2.5~\textmu m wide and 0.22~\textmu m high and contains a heavily doped contact region. The optical mode is mainly confined to the central rib. The aluminum anode and cathode are positioned on the two raised silicon regions, respectively. Each electrode is 1.2~\textmu m wide and 0.5~\textmu m thick.

The doping concentrations are chosen to balance modulation efficiency and optical propagation loss. All doped regions have Gaussian doping profiles. The N- and P-doped regions in the waveguide core form a PN junction, with doping concentrations on the order of $10^{17}~\mathrm{cm^{-3}}$. Under reverse bias, the depletion region of this junction expands. The heavily doped $N^{++}$ and $P^{++}$ contact regions are located away from the waveguide core. Their doping concentrations are on the order of $10^{19}~\mathrm{cm^{-3}}$. These regions provide low-resistance ohmic contacts with the aluminum electrodes.

\begin{figure}[t]
 \centering
 \includegraphics[width=1\linewidth]{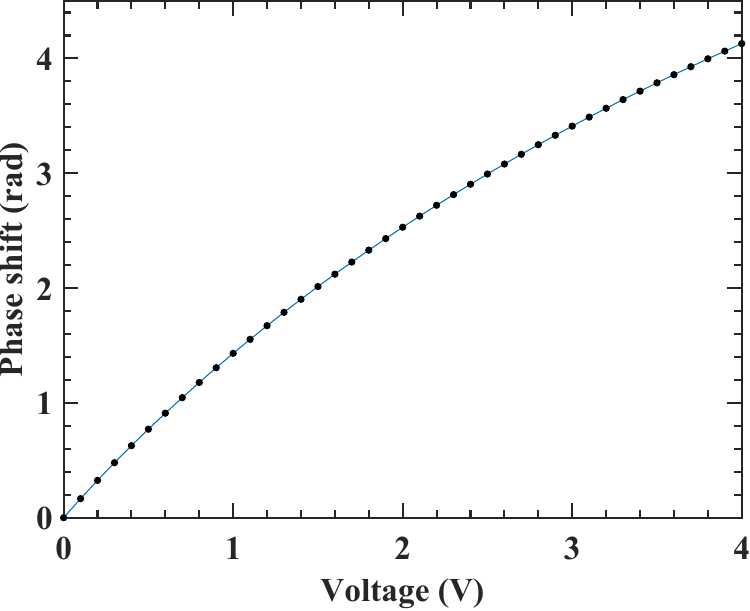} 
 \caption{ Phase shift of the carrier-depletion phase modulator relative to the 0~V bias condition as a function of applied cathode voltage swept from 0 to 4~V with a 0.1~V step.}
 \label{fig:phase_shift}
\end{figure}

 The carrier-depletion phase modulator operates based on the plasma dispersion effect of silicon. When a reverse bias is applied to the cathode, the PN junction in the waveguide core enters the depletion regime: the depletion region width expands with increasing bias voltage, leading to a significant reduction in the concentration of free carriers (electrons and holes) in the junction region. Since the refractive index of silicon exhibits a negative correlation with free carrier concentration, the dynamically tuned refractive index alters the phase of 1550~\text{nm} light propagating through the waveguide, realizing electro-optic phase modulation. We simulated the carrier distribution in the waveguide region under cathode biases ranging from 0 to 4~V with a 0.1~V step using Lumerical CHARGE. Subsequently, the carrier profiles under each bias condition were imported into Lumerical MODE, where the finite-difference eigenmode (FDE) solver was employed to calculate the effective refractive index of the 1550~\text{nm} fundamental TE optical mode for each carrier configuration. The resulting S-parameter matrix was then imported into Lumerical INTERCONNECT to construct a compact model of the phase modulator with a total length of 9555~\textmu m. Fig.~\ref{fig:phase_shift} plots the phase shift of the phase modulator relative to the 0~V bias condition under varying applied voltages. Within the 0--4~V bias range, the device covers the full $0$ to $\pi$ phase shift range, fully meeting the operational requirements of the encoding module.

\subsection[Security Vulnerability Assessment Induced by Phase Modulator Imperfections]{Security Vulnerability Assessment Induced by Phase Modulator Imperfections}
\label{section4b} 

\begin{figure}[t]
 \centering
 \includegraphics[width=1\linewidth]{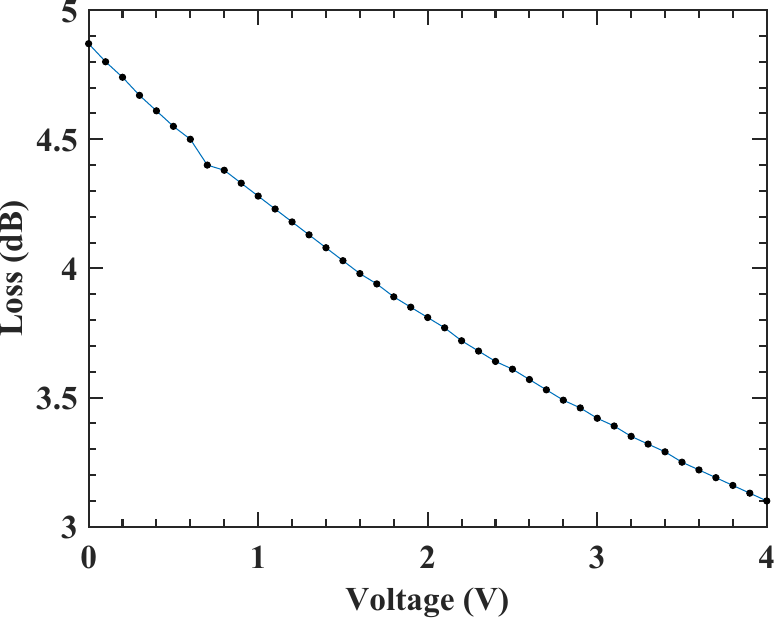} 
 \caption{ Propagation loss of the carrier-depletion phase modulator as a function of applied cathode voltage swept from 0 to 4~V with a 0.1~V step.}
 \label{fig:Loss_V}
\end{figure}

 Carrier-depletion phase modulators tune the carrier concentration in the PN junction depletion region via reverse bias, achieving phase modulation through the plasma dispersion effect. During this process, as the modulation voltage changes the depletion region width, the reduced carrier concentration introduces a phase shift while simultaneously decreasing free-carrier absorption, thereby reducing the waveguide propagation loss. This coupled mechanism, where phase modulation is accompanied by a drop in attenuation, leads to notable variations in device loss across different modulation voltages. Using Lumerical INTERCONNECT, we evaluated the loss of the compact model exported from device simulations under various modulation voltages, and the results are shown in Fig.~\ref{fig:Loss_V}.

\begin{figure}[t]
 \centering
 \includegraphics[width=1\linewidth]{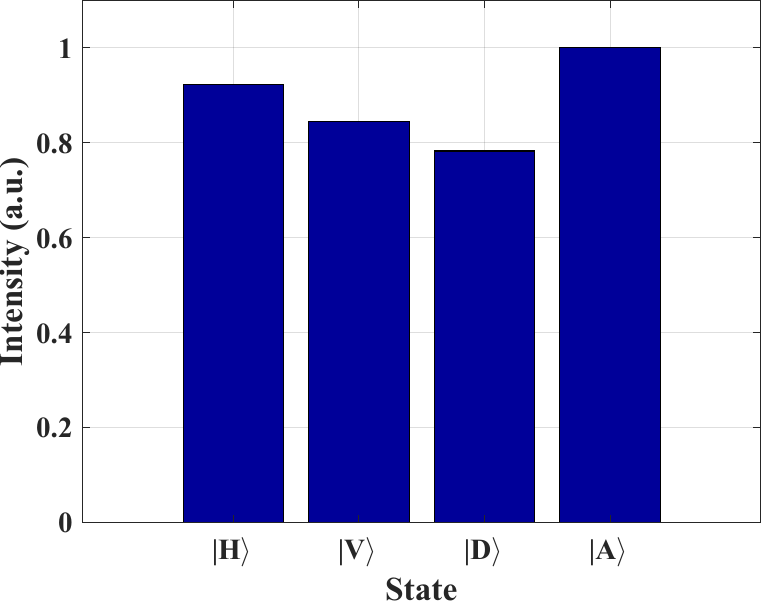} 
 \caption{ Relative intensities of different polarization states prepared using a polarization modulator with polarization-dependent loss.}
 \label{fig:PS_loss_c}
\end{figure}

 Such modulation-voltage-dependent loss results in varying insertion loss for different phase shifts generated by the carrier-depletion phase modulator, thereby causing non-idealities in quantum state preparation. As shown in Fig.~\ref{fig:phase_shift}, applying modulation voltages of 0 V, 1.1 V, and 2.7 V results in phase shifts of 0, $\pi/2$, and $\pi$, respectively, which are the required phase shift for the four quantum states modulation. We integrated the compact model of the phase modulator into the transmitter chip architecture depicted in Fig.~\ref{cml}, using it to replace the previously used ideal phase modulator model to simulate the modulation of the four quantum states: $|H\rangle$, $|V\rangle$, $|D\rangle$, and $|A\rangle$. Since each quantum state is modulated under a distinct voltage, the output optical intensities differ. We evaluated the output optical intensity of the transmitter, and the results shown in Fig.~\ref{fig:PS_loss_c} reveal that the output intensities vary across the different quantum states, directly confirming the non-idealities in quantum state preparation.

\begin{figure}[t]
 \centering
 \includegraphics[width=1\linewidth]{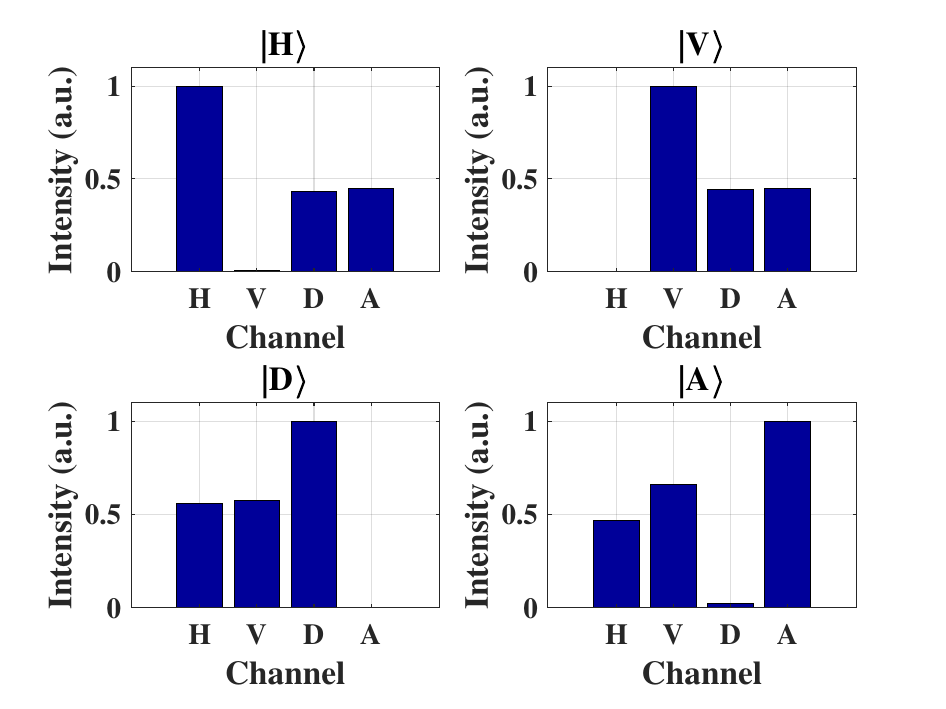} 
 \caption{ Comparison of response probabilities across different channels for various quantum states after modulation by the non-ideal phase modulator and subsequent decoding at the receiver.}
 \label{fig:his_PDL}
\end{figure}

 To evaluate how the phase-dependent loss affects quantum-state preparation and subsequent decoding, we employed the QKD system architecture shown in Fig.~\ref{cml} and simulated the receiver responses for the four prepared states. The results are shown in Fig.~\ref{fig:his_PDL}. For the $|H\rangle$, $|V\rangle$, and $|D\rangle$ states, the receiver responses remain close to the expected behavior. In contrast, for the $|A\rangle$ state, the probability of an erroneous response increases when measured in the correct basis. When measured in the mismatched basis, the response probability in the $V$ channel is also substantially higher than that in the $H$ channel.

 This asymmetry mainly arises from the phase-dependent loss of PM\textsubscript{2}. When preparing the $|H\rangle$, $|V\rangle$, and $|D\rangle$ states, PM\textsubscript{2} is operated at 0~V, such that the relevant optical components experience balanced transmission losses. In contrast, preparation of the $|A\rangle$ state requires PM\textsubscript{2} in the lower branch to introduce a relative phase shift of $\pi$, corresponding to an applied voltage of 2.7~V. At this voltage, PM\textsubscript{2} exhibits a lower transmission loss than at 0~V, resulting in an amplitude imbalance between the two polarization components and, consequently, a larger $|V\rangle$ component in the prepared state. The prepared $|A\rangle$ state therefore deviates from the ideal polarization state, producing the asymmetric receiver responses observed in Fig.~\ref{fig:his_PDL}. More generally, such state-dependent intensity variations constitute a potential side channel correlated with the prepared quantum states and therefore need to be explicitly accounted for in the security analysis. 

 For the $|H\rangle$, $|V\rangle$, and $|D\rangle$ states, when measured with the correct basis, the probability of a response in the correct channel is much higher than in the incorrect channel. In contrast, when measured with the incorrect basis, the response probabilities in the two channels are nearly identical.

\subsection[Mitigation of Phase Modulator Non-idealities]{Mitigation of Phase Modulator Non-idealities}
\label{section4c}

\begin{figure}[t]
 \centering
 \includegraphics[width=1\linewidth]{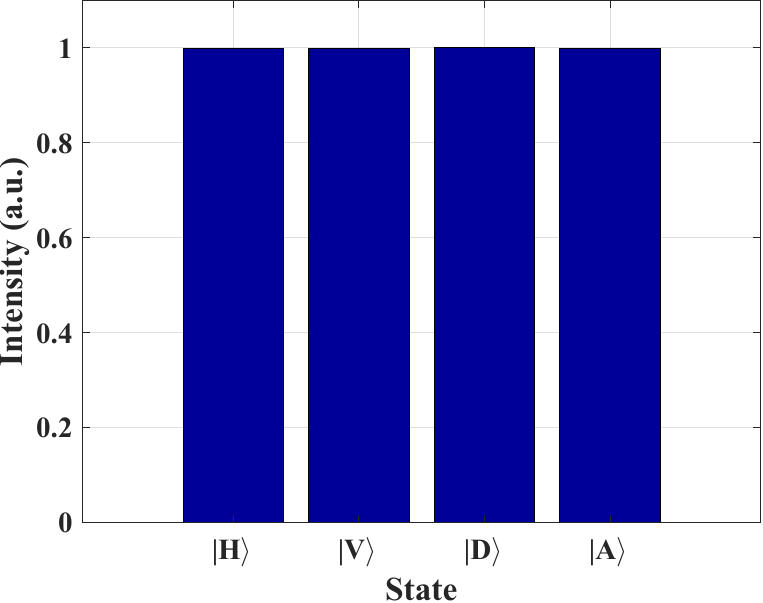} 
 \caption{ Relative intensity comparison of different quantum states modulated after attenuation compensation.}
 \label{fig:loss_2}
\end{figure}

\begin{figure}[t]
 \centering
 \includegraphics[width=1\linewidth]{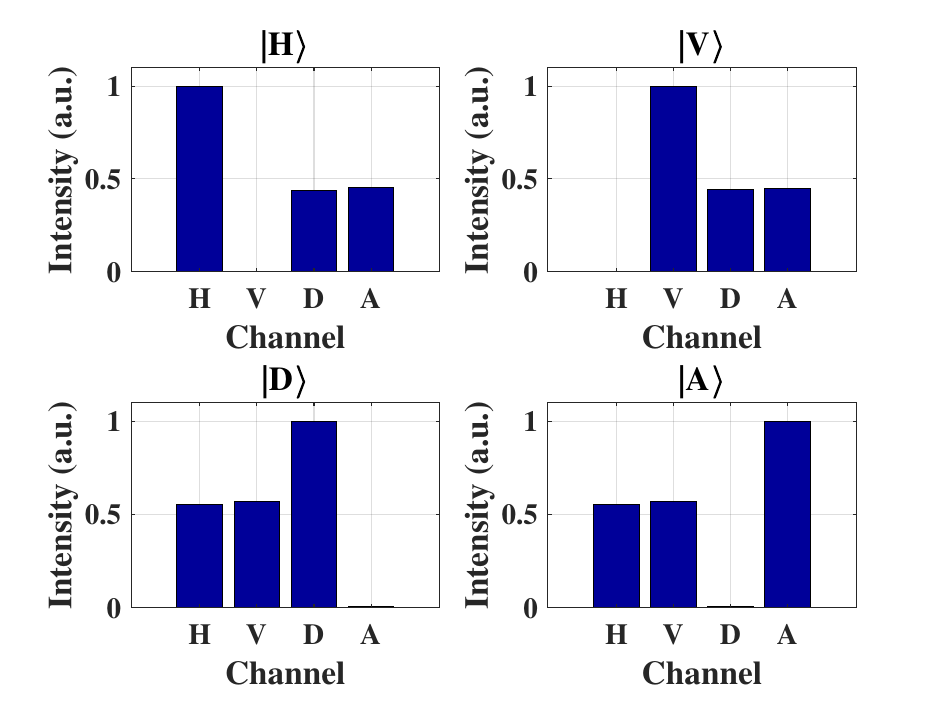} 
 \caption{ Comparison of response probabilities across different channels for various quantum states after attenuation compensation and subsequent decoding at the receiver.}
 \label{fig:his_PDL_2}
\end{figure}

 During the chip design flow, simulations allow us to identify and quantify the phase-dependent loss of the phase modulator before fabrication. This enables design adjustments before tape-out, avoiding costly redesigns. As shown in Fig.~\ref{fig:Loss_V}, the transmission loss of the phase modulator at 1.1 V and 2.7 V is 0.64 dB and 1.34 dB lower than that at 0 V, respectively. To compensate for these differences, we place an ideal variable optical attenuator (VOA) model after the phase modulator in Lumerical INTERCONNECT for a proof-of-principle demonstration. The VOA adds attenuation equal to the loss reduction at each modulation voltage, using the loss at 0 V as the reference. This equalizes the combined transmission loss of the phase modulator and VOA across the three operating voltages. Fig.~\ref{fig:loss_2} shows the relative intensities of the different quantum states after compensation, while Fig.~\ref{fig:his_PDL_2} compares their response probabilities across the receiver channels after decoding. The results show that the state-dependent intensity differences and the deviations in the channel response probabilities are reduced.

\section[Discussion and Conclusion]{Discussion and Conclusion}
\label{section5}

To address the current situation where the security evaluation of selected components is often overlooked during the design phase of QKD chips, we propose a security evaluation framework for integrated photonic components tailored to QKD chip design. Through component functionality feasibility verification, security vulnerability evaluation, and the design and validation of countermeasures, the reliability and security of integrated components used in constructing QKD chips can be improved.

The proposed framework connects device-level electromagnetic simulations with system-level compact modeling, enabling security-relevant device non-idealities to be evaluated before fabrication. We demonstrate its applicability through two representative case studies. For a receiver-side MMI, we characterize its wavelength-dependent splitting behavior, evaluate the resulting security vulnerabilities and their impact on the secret key rate, and validate a filtering-based countermeasure. For a transmitter-side carrier-depletion phase modulator, we investigate its intrinsic phase-dependent loss and the resulting state-dependent non-idealities, demonstrating that these effects can be mitigated through attenuation compensation.

The present study focuses on selected device non-idealities under specified operating conditions. Future work will extend the framework to additional physical factors and coupled component non-idealities. Recent advances in heterogeneous quantum networks highlight the importance of interoperability and components reuse across different quantum communication systems~\cite{lu2025fully}. Since components developed for classical optical communications may not satisfy QKD security assumptions, incorporating security evaluation into the chip design stage is particularly important. Through this work, we provide a viable pathway for the future design of secure and reliable QKD chips. 
 	
	\begin{acknowledgments}
 This study was supported by Quantum Science and Technology-National Science and Technology Major Project (Grant No. 2025ZD0300200), the National Natural Science Foundation of China (Nos. 62171144), Guangxi Science Foundation (Nos. 2025GXNSFAA069137, 2026GXNSFHA00640303), Guangdong Basic and Applied Basic Research Foundation (2024B1515120030), and Bagui Scholars Programme (W.X.-G., GXR-6BG2424001,GXR-1BGQ2424005).
\end{acknowledgments}
\clearpage

	\bibliographystyle{apsrev4-2}
	\bibliography{mmi1}
	\end{document}